\documentclass[aps,pra,twocolumn,showpacs,nofootinbib,longbibliography,notitlepage]{revtex4-2}
\usepackage{etex}
\usepackage{iftex}
\ifXeTeX\usepackage[T1]{fontenc}\fi
\usepackage{amsmath,amssymb,amsthm}
\usepackage[colorlinks=true,citecolor=blue,urlcolor=blue]{hyperref}
\usepackage{graphicx}
\usepackage{times,txfonts}
\usepackage{braket}
\usepackage{color}
\usepackage{natbib}
\usepackage{amsmath,blkarray}
\usepackage{mathtools}
\usepackage{latexsym}
\usepackage{graphics,epstopdf}
\usepackage{graphicx}
\usepackage{float}
\usepackage{graphicx}
\usepackage{amsfonts}
\usepackage{color,soul}
\newtheorem{theorem}{Theorem}

\newcommand{\be}{\begin{equation}}
\newcommand{\ee}{\end{equation}}
\newcommand{\ba}{\begin{eqnarray}}
\newcommand{\na}{\nonumber}
\newcommand{\ran}{\rangle}
\newcommand{\lan}{\langle}
\newcommand{\ea}{\end{eqnarray}}

\newtheorem{proposition}{Proposition}

\DeclareRobustCommand{\eqlink}[1]{Eq.~(\hyperlink{top:#1}{\ref*{#1}})}
\newcommand{\eqtop}[1]{\hypertarget{top:#1}{}}
\DeclareRobustCommand{\seclink}[1]{Sec.~\hyperref[#1]{\ref*{#1}}}
\DeclareRobustCommand{\applink}[1]{Appendix~\hyperref[#1]{\ref*{#1}}}
\DeclareRobustCommand{\thmlink}[1]{Theorem~\hyperref[#1]{\ref*{#1}}}
\DeclareRobustCommand{\proplink}[1]{Proposition~\hyperref[#1]{\ref*{#1}}}
\DeclareRobustCommand{\figlink}[1]{Fig.~\hyperlink{top:#1}{\ref*{#1}}}
\newsavebox{\figbox}
\newcommand{\figtop}[2]{\sbox{\figbox}{#2}\leavevmode\raisebox{\ht\figbox}[0pt][0pt]{\hypertarget{top:#1}{}}\usebox{\figbox}}
\begin{document}
	\title{ Certifying full network nonlocality in two-forked tree-shaped networks with arbitrarily many parties and inputs }
		\author{Sneha Munshi}
        \email{snehamunshi5@gmail.com}
        \author{Seok Hyung Lie}
	    \email{seokhyung@unist.ac.kr}
	\affiliation{Ulsan National  Institute of Science and Technology, South Korea}
	
	\begin{abstract}
Network nonlocality arises from multiple independent sources, in contrast to standard multipartite Bell nonlocality, which involves a single source. Certifying that the nonlocality stems from the entire network requires every source to be nonlocal, a property known as full network nonlocality (FNN) [\href{https://doi.org/10.1103/PhysRevLett.128.010403}{Phys. Rev. Lett. \textbf{128}, 010403 (2022)}]. We consider an $n$-layer two-forked tree-shaped (TFTS) network with an arbitrary number of parties and an unbounded number of inputs per party. We first propose a generalized nonlinear network inequality, derive its optimal quantum violation without assuming the dimension of the system, and show that even this optimal violation does not certify FNN. We then propose a new linear network inequality, derive its dimension-independent optimal quantum violation, and obtain the exact condition on the number of measurements and layers for which it certifies every source of the outermost layer to be nonlocal. Based on this, we develop an $(n-1)$-level verification procedure in which each level certifies the sources of the corresponding layer to be nonlocal. Satisfying all levels certifies FNN, whereas a given level cannot be satisfied if the corresponding layer contains a local, and hence potentially untrusted, source. Such layer-resolved certification is a step towards device-independent self-testing and secure communication in quantum networks.
\end{abstract}
	\maketitle

\section{Introduction}\label{sec:intro}
Bell's theorem~\cite{Bell1964} shows that no local hidden-variable model can reproduce the correlations predicted by quantum theory. A Bell violation is read off directly from the observed statistics, with no assumption about how the devices work internally, and this is what makes it useful for device-independent tasks such as quantum key distribution~\cite{Acin2007} and certified randomness generation~\cite{Pironio2010} (see Ref.~\cite{Brunner2014} for a review).

\begin{figure}[t]
\figtop{fig:tfts}{\includegraphics[width=\columnwidth]{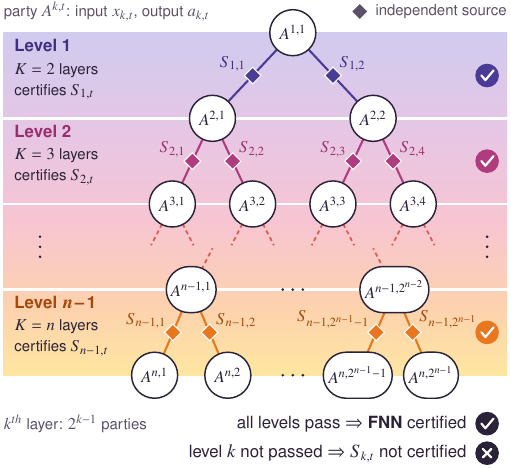}}
\caption{The $n$-layered TFTS network and its layer-by-layer verification. Each node $A^{k,t}$ represents the party Alice$_{k,t}$, and each edge represents an independent source $S_{k,t}$ shared by the two parties it connects. At level $k$, the test on the network formed by the first $K=k+1$ layers certifies the sources $S_{k,t}$ to be nonlocal. Passing all $n-1$ levels therefore certifies full network nonlocality (FNN), whereas if level $k$ is not passed, the sources $S_{k,t}$ are not certified, as they may include a local source.}
\label{fig:tfts}
\end{figure}

 However, practical quantum communication is expected to rely on networks rather than on a single source. In the envisioned quantum internet~\cite{Wehner2018}, a number of independent sources distribute entangled systems among different subsets of nodes. The independence of the sources constrains classical models more strongly than the standard multipartite Bell scenario, in which a single source is shared by all parties, and it gives rise to a conceptually distinct form of nonlocality, termed network nonlocality~\cite{Branciard2010,Branciard2012,Tavakoli2022}. Among the possible topologies, star-shaped and linear-chain networks have been investigated most extensively~\cite{Tavakoli2014,Munshi2021,Kumar2022,snehachsh,snehaadp,Sneha2023}.

The violation of an $n$-locality inequality certifies only that the network as a whole is nonclassical; the same violation can occur even when one of the sources is entirely classical. Full network nonlocality (FNN)~\cite{PozasKerstjens2022} addresses this limitation by requiring that the correlations cannot be reproduced when any single source is classical, even if all other sources are allowed arbitrary nonlocal no-signaling correlations. FNN has been observed experimentally~\cite{Gu2023}, but the original proposals rely on entangled joint measurements at the central node, such as the elegant joint measurement~\cite{Tavakoli2021}, which are difficult to implement. For star-shaped and linear-chain networks with an arbitrary number of parties and inputs, it was recently shown that two-outcome measurements suffice to certify FNN~\cite{MunshiPRL}.

Realistic networks often branch, and the simplest branching network is the two-forked tree-shaped (TFTS) network. In an $n$-layer TFTS network each non-leaf node shares independent sources with two nodes in the next layer, giving $2^n-1$ parties and $2^n-2$ sources. Yang \emph{et al.} derived the corresponding $(2^n-2)$-locality inequalities with two measurements per party~\cite{Yang2021}, and later proposed an inequality with an arbitrary number of binary measurements per party for the three-layer network, restricted to two-qubit systems~\cite{Yang2023EPJP}. The approach has also been extended to trees with an arbitrary number of forks~\cite{Yang2022Entropy}. Using these inequalities, Sun \emph{et al.} showed that network nonlocality can be shared among sequential observers in TFTS networks~\cite{Sun2024}, and that with unsharp Bell-state measurements the number of observers becomes unbounded~\cite{Sun2025}. Network steering in TFTS networks has been studied as well~\cite{Yang2023}. 

The violation of a network inequality shows that the sources cannot all be local, but it does not guarantee that every source is nonlocal. For this, every model with even one local source must be ruled out, and the strength of the conclusion depends on what the other sources are allowed to be. Luo \emph{et al.}~\cite{Luo2024} distinguish two notions: FNN, which limits the other sources only by the no-signaling principle, and full quantum network nonlocality (FQNN), which requires them to obey quantum theory. FNN excludes a larger class of models and therefore implies FQNN. For both notions, the same work derives inequalities for chains and stars with two or three inputs per party, and treats general networks by decomposition into such subnetworks; related hierarchies are studied in Ref.~\cite{LuoFei2024}. For FQNN, Yang \emph{et al.}~\cite{Yang2026} reduced the number of tests: an $n$-layer tree is certified layer by layer with $n-1$ nonlinear inequalities and two inputs per party. For arbitrary configurations, a single nonlinear inequality with two inputs per party was proposed in Ref.~\cite{Yang2026arXiv} and applied, among others, to the three-layer TFTS network.

Can such a layer-by-layer certification also be achieved for FNN, i.e., without assuming that the other sources obey quantum theory? Here we show that it can, for TFTS networks of any depth. We first prove that a natural family of nonlinear inequalities is not sufficient: for any number of layers and inputs, even the optimal quantum value can be reproduced with one local source if the others are arbitrary nonlocal no-signaling resources. We therefore propose a linear inequality with an arbitrary number $m$ of inputs per leaf party, derive its optimal quantum value for all $m$ and $n$ independently of the dimension, and prove a tight bound for models with a local source feeding a leaf party. Comparing these values yields the exact condition on $m$ and $n$ for certifying every source of the outermost layer: $m=2$ always fails, whereas for every $n$ a sufficiently large $m$ succeeds.

A single inequality, however, does not test the sources that connect only non-leaf parties. We therefore apply it layer by layer, which certifies FNN of the entire network with $n-1$ tests, using only two-outcome measurements and no entangled joint measurement. The conclusion is stronger than FQNN, since the other sources need not obey quantum theory.

The paper is organized as follows. In \seclink{sec:network} we introduce the TFTS network and the nonlinear inequality, whose optimal quantum violation is derived in \applink{A}. In \seclink{III} we show that this violation does not certify FNN (\proplink{prop:nonlinear}). In \seclink{sec:linear} we propose the linear inequality, \eqlink{Inm}, derive the condition under which it certifies the outermost layer, and obtain the layer-by-layer certification, stated in \thmlink{thm:FNN}. The optimal quantum value is derived in \applink{C}, and the case $n=3$, $m=5$ is worked out in \applink{B}. In \seclink{sec:discussion} we compare our results with previous work and discuss open problems.
                \section{$n$-layered two-forked tree-shaped (TFTS) network}\label{sec:network}
\begin{figure}[t]
\figtop{fig:layer}{\includegraphics[width=\columnwidth]{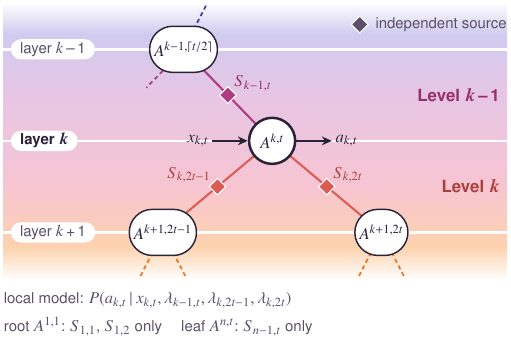}}
\caption{One layer of the TFTS network. The party $A^{k,t}$ in layer $k$, with $1<k<n$, receives the input $x_{k,t}$ and obtains the outcome $a_{k,t}$. It holds the systems of three independent sources, sharing $S_{k-1,t}$ with its parent $A^{k-1,\lceil t/2\rceil}$, and $S_{k,2t-1}$ and $S_{k,2t}$ with its children $A^{k+1,2t-1}$ and $A^{k+1,2t}$. In a local hidden variable model, $a_{k,t}$ therefore depends only on $x_{k,t}$ and on the hidden variables $\lambda_{k-1,t}$, $\lambda_{k,2t-1}$ and $\lambda_{k,2t}$ of these sources. The root $A^{1,1}$ holds only $S_{1,1}$ and $S_{1,2}$, and each leaf $A^{n,t}$ only $S_{n-1,t}$. As in \figlink{fig:tfts}, the colors distinguish verification levels, with $S_{k-1,t}$ certified at level $k-1$ and $S_{k,2t-1}$ and $S_{k,2t}$ at level $k$. Dashed lines lead to the rest of the network.}
\label{fig:layer}
\end{figure}

We consider a two-forked $n$-layered tree-shaped network as depicted in \figlink{fig:tfts}, featuring $2^n-1$ nodes with $2^n-2$ independent sources such that there is a single source between any two adjacent nodes. The nodes are denoted as Alice$_{k,t}$ where $k\in [n], t\in[2^{k-1}]$ and the sources are denoted by $S_{k',t'}$ where $k'\in [n-1], t'\in[2^{k'}]$ such that   each source $S_{k',t'}$ distributes a system to the adjacent parties Alice$_{k',\lceil t'/2\rceil}$ and Alice$_{k'+1,t'}$. For this construction, the root Alice$_{1,1}$ holds the joint system generated by the adjacent sources $S_{1,1}$ and $S_{1,2}$. Each leaf node (a node in the $n$th layer) Alice$_{n,t}$, $t\in[2^{n-1}]$, receives the system from the single source $S_{k',t'}$ with $(k',t')=(n-1,t)$. Every other node Alice$_{k,t}$ with $1<k<n$ holds the joint system generated by its three adjacent sources: $S_{k-1,t}$, shared with its parent, and $S_{k,2t-1}$ and $S_{k,2t}$, shared with its children, as shown in \figlink{fig:layer}. In the local hidden variable model, each source is associated with a hidden variable  $\lambda_{k',t'}$ where $k'\in [n-1], t'\in[2^{k'}]$.     

In the $n$-layer TFTS network, each Alice$_{k,t}$ receives the input $x_{k,t}$. Upon choosing the measurement settings  $A^{k,t}_{x_{k,t}}$ correspondingly, they obtain the outcome  $a_{k,t}\in\{0,1\}$ (see \figlink{fig:layer}). Since the sources are independent, the joint probability distribution of the hidden variables can be factorized as
\begin{equation}
P(\lambda_{1,1},\lambda_{1,2},\dots,\lambda_{n-1,2^{n-1}-1},\lambda_{n-1,2^{n-1}})
=\prod_{\substack{k'\in[n-1]\\ t'\in[2^{k'}]}}P(\lambda_{k',t'})
\end{equation}

Hence the joint probability can be written as
\begin{align}
P(\mathbf{a}|\mathbf{x})={}&\int\!\!\int\!\cdots\!\int\Bigg[\prod_{\substack{k'\in[n-1]\\ t'\in[2^{k'}]}}d\lambda_{k',t'}\,P(\lambda_{k',t'})\Bigg]\nonumber\\
&\times P(a_{1,1}|x_{1,1},\lambda_{1,1},\lambda_{1,2})\nonumber\\
&\times\prod_{k=2}^{n-1}\prod_{t=1}^{2^{k-1}}P(a_{k,t}|x_{k,t},\lambda_{k-1,t},\lambda_{k,2t-1},\lambda_{k,2t})\nonumber\\
&\times\prod_{t=1}^{2^{n-1}}P(a_{n,t}|x_{n,t},\lambda_{n-1,t})
\end{align}
where $\mathbf{a}=a_{1,1},a_{2,1},\dots,a_{n,2^{n-1}}$ and $\mathbf{x}=x_{1,1},x_{2,1},\dots,x_{n,2^{n-1}}$.

Let us consider an arbitrary party unbounded input scenario where each of the leaf parties  (Alice$_{n,t},t\in[2^{n-1}]$) receives the input $x_{n,t}\in[m]$ and the root along with  the parent parties (Alice$_{k,t},k\in[n-1],t\in[2^{k-1}]$) receive the inputs $x_{k,t}\in[2^{m-1}]$ and perform the measurements on the dichotomic observables $A^{k,t}_{x_{k,t}}$ accordingly.  We first propose the following generalized nonlinear network inequality:\eqtop{deltapncnm}
\begin{equation}
\label{deltapncnm}
(\Delta^{n,m})_{n\text{-}l}=\sum_{y=1}^{2^{m-1}}\sqrt[2^{n-1}]{|\langle J^{n,m}_{y}\rangle|}\leq\alpha_{m}=\sum_{q=0}^{\lfloor m/2\rfloor}\binom{m}{q}(m-2q)
\end{equation}
        where $J_{y}^{n,m}$
        is defined as\eqtop{Inmi}
\begin{align}\label{Inmi}
J_{y}^{n,m}&=\prod_{t=1}^{2^{n-1}}\bigg(\sum_{x_{n,t}=1}^{m}(-1)^{z^{y}_{x_{n,t}}}A^{n,t}_{x_{n,t}}\bigg)\otimes\bigg(\prod_{k=1}^{n-1}\prod_{t=1}^{2^{k-1}}A^{k,t}_y\bigg)\nonumber\\
&=\prod_{t=1}^{2^{n-1}}\big(J_{y}^{n,m,t}\big)\otimes\prod_{k=1}^{n-1}\prod_{t=1}^{2^{k-1}}A^{k,t}_y
\end{align}
         where for convenience, we denote $J_{y}^{n,m,t}=\sum_{x_{n,t}=1}^{m}(-1)^{z^{y}_{x_{n,t}}}A^{n,t}_{x_{n,t}}$ and  $y=x_{k\neq n,t}$.
   
   Here $z_{x_{n,t}}^y$  takes a value of either $0$ or $1$, which is fixed by using the following encoding scheme adopted in \cite{Ghorai2018,Munshi2021}. Consider that   $z^{y}\in\{0,1\}^{m}$ is an $m$-bit string with the first bit fixed to be $0$. Then, $z_{x_{n,t}}^y\in \{0,1\}$ is the $(x_{n,t})^{th}$ bit with $y\in \{1,2...2^{m-1}\}$.

The local bound in \eqlink{deltapncnm} can be derived as follows. In a local model, the observables are dichotomic, $A^{k,t}_{x_{k,t}}\in\{+1,-1\}$, which implies $|\langle J_y^{n,m}\rangle|\leq\prod_{t=1}^{2^{n-1}}\zeta_t^y$ with $\zeta_t^y=\int d\lambda_{n-1,t}\,P(\lambda_{n-1,t})\,|\langle J_y^{n,m,t}\rangle_{\lambda_{n-1,t}}|$. Using the generalized H\"older inequality\eqtop{eq:holder}
\begin{equation}
\sum_{y=1}^{2^{m-1}}\bigg(\prod_{t=1}^{2^{n-1}}\zeta_t^y\bigg)^{\frac{1}{2^{n-1}}}\leq\prod_{t=1}^{2^{n-1}}\bigg(\sum_{y=1}^{2^{m-1}}\zeta_t^y\bigg)^{\frac{1}{2^{n-1}}},\quad\zeta_t^y\geq0,
\label{eq:holder}
\end{equation}
together with $\sum_{y=1}^{2^{m-1}}\zeta_t^y\leq\alpha_m$ for each leaf party, as derived in Ref.~\cite{Munshi2021}, we obtain \eqlink{deltapncnm}.

Note that the inequality in \eqlink{deltapncnm} reduces to the well-known bilocality inequality proposed by  Branciard \emph{et al.}~\cite{Branciard2012} for $m=n=2$. For arbitrary $n$ and $m=2$, it reduces to the inequality of Ref.~\cite{Yang2021}. With a suitable choice of coefficients, \eqlink{deltapncnm} can also be obtained from the general construction of Ref.~\cite{Xiao2025}. 
 Without loss of generality, we consider the following state $|\psi\rangle =\prod_{k'\in[n-1],t'\in[2^{k'}]}|\psi\rangle_{k',t'}$ where $|\psi\rangle_{k',t'}$ is the state shared by the source $S_{k',t'}$ between two adjacent parties.  The optimal quantum value of $(\Delta^{n,m})_{Q}$ is\eqtop{Copt} 
\begin{equation}
\label{Copt}
(\Delta^{n,m})_{Q}^{\mathrm{opt}}=2^{m-1}\sqrt{m}
\end{equation}
which is larger than $\alpha_{m}$ in \eqlink{deltapncnm} for any arbitrary $m,n\geq2$. The detailed derivation is provided in \applink{A}.

\section{Test of full network nonlocality in TFTS network}\label{III}

In order to investigate whether the optimal quantum
violation of the network inequality in \eqlink{deltapncnm}
certifies FNN in a TFTS network, let us first
introduce the LNL model. In a local--nonlocal (LNL) model, at least one source is local, while the others are independent and can distribute arbitrary no-signaling resources, including nonlocal ones, as in the definition of FNN~\cite{PozasKerstjens2022}. In this construction,
there are two different classes of independent
sources $S_p$ and $S_l$, where
$S_p=\{S_{k',t'}:k'\in[n-2],t'\in[2^{k'}]\}$
and $S_l=\{S_{n-1,t'}:t'\in[2^{n-1}]\}$.
The sources belonging to the class $S_p$
distribute physical systems between the root
and intermediate parties, whereas each source
belonging to the class $S_l$ distributes physical
systems between a leaf party and its adjacent
parent party. Hence, the set of all independent
sources in the network can be written as
$S=S_p\cup S_l$.

Based on the construction of the network inequality
in \eqlink{deltapncnm}, we first investigate
whether the optimal quantum value of the network
functional can be reproduced by an LNL model
featuring a local source belonging to the
class $S_l$. Without loss of generality, let us
consider one of the sources belonging to the
class $S_l$, say $S_{n-1,1}$, to be a local
source characterized by the hidden variable
$\lambda$, and allow all the remaining sources
in $S\setminus\{S_{n-1,1}\}$ to distribute
physical systems capable of producing arbitrary
nonlocal
no-signaling correlations upon performing
measurements on them.

For the present
construction, each of the root and intermediate parties uses $(m-1)$ bits of local randomness,
independent of the sources, to select a single
input $x_{k,t}\in[2^{m-1}]$ and performs the
corresponding measurement on each of its systems.
The party then announces a single binary outcome
given by the sum modulo two of the individual
measurement outcomes.

For instance, the root party Alice$_{1,1}$
receives systems from the sources $S_{1,1}$
and $S_{1,2}$, uses its input
$x_{1,1}\in[2^{m-1}]$ to perform the corresponding
measurements on both systems, obtains the
measurement outcomes $a_{1,1}^{1}$ and
$a_{1,1}^{2}$, respectively, and announces
$a_{1,1}=a_{1,1}^{1}\oplus a_{1,1}^{2}$.
Similarly, Alice$_{k,t}$, with $1<k<n$,
receives systems from the sources $S_{k-1,t}$,
$S_{k,2t-1}$ and $S_{k,2t}$, uses its input
$x_{k,t}\in[2^{m-1}]$ to perform the corresponding
measurements on the three systems, obtains the
measurement outcomes $a_{k,t}^{0}$, $a_{k,t}^{1}$
and $a_{k,t}^{2}$, respectively, and announces
$a_{k,t}=a_{k,t}^{0}\oplus a_{k,t}^{1}
\oplus a_{k,t}^{2}$.
Each leaf party Alice$_{n,t}$ performs the
measurement corresponding to its input
$x_{n,t}\in[m]$ on the system received from
the source $S_{n-1,t}$ and announces the
measurement outcome $a_{n,t}$.

For convenience, we denote $a_{n,t}^{0}\equiv a_{n,t}$
and define $j_t=1$ for odd $t$ and $j_t=2$
for even $t$. Accordingly, the measurement
outcomes obtained by Alice$_{k,\lceil t/2\rceil}$
and Alice$_{k+1,t}$ upon performing measurements
on their respective systems received from the
source $S_{k,t}$ are denoted by
$a_{k,\lceil t/2\rceil}^{j_t}$ and
$a_{k+1,t}^{0}$, respectively.

Hence, the joint probability distribution for
the above LNL model can be written as\eqtop{eq:LNL_probability}
\begin{align}
P(\mathbf{a}|\mathbf{x})
=&\int d\lambda\,P(\lambda)
\sum_{\{a_{k,t}^{0},a_{k,t}^{1},a_{k,t}^{2}\}}^{\prime}
P(a_{n-1,1}^{1}|x_{n-1,1},\lambda)\,
P(a_{n,1}|x_{n,1},\lambda)
\nonumber\\
&\times
\prod_{\substack{
k\in[n-1],\,t\in[2^k]\\
(k,t)\neq(n-1,1)
}}
P_{\mathrm{NS}}\Big(
a_{k,\lceil t/2\rceil}^{j_t},a_{k+1,t}^{0}
\Big|
x_{k,\lceil t/2\rceil},x_{k+1,t}
\Big).
\label{eq:LNL_probability}
\end{align}
Here, $\mathbf{a}=(a_{1,1},a_{2,1},\ldots,
a_{n,2^{n-1}})$ and
$\mathbf{x}=(x_{1,1},x_{2,1},\ldots,
x_{n,2^{n-1}})$. The primed summation runs
over all individual measurement outcomes of
the root and intermediate parties compatible
with their respective announced outcomes under
the aforementioned modulo-two constraints.
For the local source $S_{n-1,1}$, the individual
measurement outcomes of the two adjacent parties
depend on their respective inputs and the
shared hidden variable $\lambda$.

For each pair of adjacent parties
Alice$_{k,\lceil t/2\rceil}$ and Alice$_{k+1,t}$,
the correlations obtained by performing
measurements on their respective systems
received from the source
$S_{k,t}\in S\setminus\{S_{n-1,1}\}$
satisfy the following no-signaling conditions:\eqtop{eq:NScond}
\begin{align}
&\sum_{a_{k,\lceil t/2\rceil}^{j_t}}
P_{\mathrm{NS}}\Big(
a_{k,\lceil t/2\rceil}^{j_t},a_{k+1,t}^{0}
\Big|
x_{k,\lceil t/2\rceil},x_{k+1,t}
\Big)
=
P(a_{k+1,t}^{0}|x_{k+1,t}),
\nonumber\\[2mm]
&\sum_{a_{k+1,t}^{0}}
P_{\mathrm{NS}}\Big(
a_{k,\lceil t/2\rceil}^{j_t},a_{k+1,t}^{0}
\Big|
x_{k,\lceil t/2\rceil},x_{k+1,t}
\Big)
=
P(a_{k,\lceil t/2\rceil}^{j_t}
|x_{k,\lceil t/2\rceil}).
\label{eq:NScond}
\end{align}

The LNL model of \eqlink{eq:LNL_probability} admits many
different strategies, since the no-signaling correlations of the
sources in $S\setminus\{S_{n-1,1}\}$ and the local responses of the
two parties sharing $S_{n-1,1}$ can be chosen freely. Among all of
them, the maximum value of $(\Delta^{n,m})_{\mathrm{LNL}}$ is
achieved by the following strategy.

For the systems distributed by the sources
belonging to the class $S_p$, the measurements
performed by the corresponding adjacent parties
yield perfectly correlated uniformly random
outcomes, such that\eqtop{ns1}
\begin{align}
&P_{\mathrm{NS}}\Big(
a_{k,\lceil t/2\rceil}^{j_t},a_{k+1,t}^{0}
\Big|
x_{k,\lceil t/2\rceil},x_{k+1,t}
\Big)
\nonumber\\
&=
\begin{cases}
\dfrac{1}{2},
&
a_{k,\lceil t/2\rceil}^{j_t}
\oplus a_{k+1,t}^{0}=0,
\\[2mm]
0,&\text{otherwise},
\end{cases}
\label{ns1}
\end{align}
where $k\in[n-2]$ and $t\in[2^k]$.

For the systems distributed by the sources
belonging to the class
$S_l\setminus\{S_{n-1,1}\}$, the measurements
performed by the corresponding adjacent parties
yield nonlocal no-signaling correlations satisfying
the no-signaling conditions of \eqlink{eq:NScond}, such that\eqtop{eq:NS_leaf_sources}
\begin{align}
&P_{\mathrm{NS}}\Big(
a_{n-1,\lceil t/2\rceil}^{j_t},a_{n,t}
\Big|
x_{n-1,\lceil t/2\rceil},x_{n,t}
\Big)
\nonumber\\
&=
\begin{cases}
\dfrac{1}{2},
&
a_{n-1,\lceil t/2\rceil}^{j_t}
\oplus a_{n,t}=z^{y}_{x_{n,t}},
\\[2mm]
0,&\text{otherwise},
\end{cases}
\label{eq:NS_leaf_sources}
\end{align}
where $y=x_{n-1,\lceil t/2\rceil}$ and
$t\in[2^{n-1}]\setminus\{1\}$.
For the local source $S_{n-1,1}$, the hidden variable $\lambda$
is taken to be uniformly distributed over all $m$-bit strings with the
first bit fixed to zero. As shown below, this uniform distribution is
what maximizes $(\Delta^{n,m})_{\mathrm{LNL}}$, since it shares the
contribution of the local source equally among all inputs $y$.
Alice$_{n,1}$ announces
$a_{n,1}(x_{n,1},\lambda)=\lambda_{x_{n,1}}$, the $x_{n,1}$th bit of
$\lambda$, and the individual outcome of Alice$_{n-1,1}$ for her
input $y=x_{n-1,1}$ is chosen such that
\begin{align}
(-1)^{a^{1}_{n-1,1}(y,\lambda)}
=\operatorname{sgn}\Bigg[\sum_{x_{n,1}=1}^{m}
(-1)^{z^{y}_{x_{n,1}}+\lambda_{x_{n,1}}}\Bigg],
\end{align}
where either outcome can be assigned whenever the sum vanishes.

With this strategy, owing to the modulo-two postprocessing of
the individual outcomes, each source belonging to $S_p$ contributes
unity to $|\langle J_y^{n,m}\rangle_{\mathrm{LNL}}|$ according to
\eqlink{ns1}, and each source belonging to
$S_l\setminus\{S_{n-1,1}\}$ contributes $m$ according to
\eqlink{eq:NS_leaf_sources}. The local source contributes
\begin{align}
q_y\equiv\int d\lambda\,P(\lambda)
\left|\sum_{x_{n,1}=1}^{m}
(-1)^{z^{y}_{x_{n,1}}+a_{n,1}(x_{n,1},\lambda)}\right|
=\frac{\alpha_m}{2^{m-1}}
\end{align}
for every $y\in[2^{m-1}]$, where the last equality follows from the
uniform distribution of $\lambda$. Since $\sum_{y=1}^{2^{m-1}}q_y=\alpha_m$
for the LNL model with a local source in $S_l$ and the function $f(x)=x^{1/2^{n-1}}$ is concave,
$(\Delta^{n,m})_{\mathrm{LNL}}$ is largest when all $q_y$ are equal,
which is exactly what the uniform distribution of $\lambda$ ensures;
a non-uniform $\lambda$ (for instance, a fixed string) gives unequal
$q_y$ and hence a smaller value. 

For the above strategy, the no-signaling correlations in
Eqs.~(\ref{ns1}) and~(\ref{eq:NS_leaf_sources}) attain the
algebraic maxima of their respective contributions to the
functional in Eq.~(\ref{deltapncnm}), while the local
deterministic strategy optimizes the contribution of the
local source. Hence, the maximum achievable value for
any LNL model with $S_{n-1,1}$ being local is\eqtop{eq:LNL_max}
\begin{align}
(\Delta^{n,m})^{\mathrm{max}}_{\mathrm{LNL}}
&=\sum_{y=1}^{2^{m-1}}
\left(m^{2^{n-1}-1}\,\frac{\alpha_m}{2^{m-1}}
\right)^{\frac{1}{2^{n-1}}}
\nonumber\\
&=(m2^{m-1})^{1-\frac{1}{2^{n-1}}}
(\alpha_m)^{\frac{1}{2^{n-1}}}.
\label{eq:LNL_max}
\end{align}

\begin{figure}[t]
\figtop{ratio}{\includegraphics[width=\columnwidth]{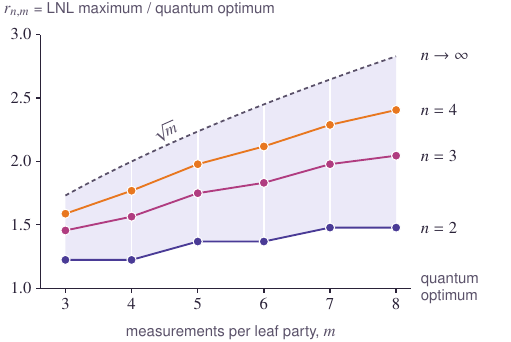}}
\caption{Ratio $r_{n,m}$ of the maximum value of the LNL model to the optimal quantum value of the inequality in \eqlink{deltapncnm}, plotted against the number of measurements $m$ of each leaf party for $n=2$, $3$ and $4$ layers. The ratio increases with $n$ and tends to $\sqrt{m}$ (dashed line) as $n\to\infty$. Hence the values for every $n\geq 2$ lie in the shaded region, which stays above $r_{n,m}=1$, where the LNL model would only just reach the optimal quantum value. Solid lines are guides to the eye.}
\label{ratio}
\end{figure}
Let us define the ratio to compare $(\Delta^{n,m})_{\mathrm{LNL}}$ and $(\Delta^{n,m})^{\mathrm{opt}}_{Q}$ as $r_{n,m}=[(m2^{m-1})^{1-1/2^{n-1}}(\alpha_m)^{1/2^{n-1}}]/(2^{m-1}\sqrt{m})$. The ratio simplifies to $r_{n,m}=\sqrt m\,[\alpha_m/(m2^{m-1})]^{1/2^{n-1}}$, which is plotted in \figlink{ratio}. It leads to the following result.

\begin{proposition}\label{prop:nonlinear}
For all $n,m\geq2$, an LNL model with a single local source reaches or exceeds the optimal quantum value of \eqlink{deltapncnm}. Hence no quantum violation of \eqlink{deltapncnm} certifies FNN.
\end{proposition}
\begin{proof}
By \eqlink{eq:LNL_max}, it suffices to show that $r_{n,m}\geq1$. In \eqlink{deltapncnm}, the factor $m-2q$ lies between $0$ and $m$, so that $m-2q\geq(m-2q)^2/m$. Moreover, the terms of the sum $\sum_{q=0}^{m}\binom{m}{q}(m-2q)^2=m2^m$ are symmetric under $q\to m-q$, so that the terms with $q\leq\lfloor m/2\rfloor$ contribute exactly half of it. Hence,
\begin{equation*}
\alpha_m\geq\frac1m\sum_{q=0}^{\lfloor m/2\rfloor}\binom{m}{q}(m-2q)^2=2^{m-1}.
\end{equation*}
Therefore, $r_{n,m}\geq m^{1/2-1/2^{n-1}}\geq1$ for all $n\geq2$.
\end{proof}

Equality holds only for $n=m=2$, and $r_{n,m}\to\sqrt m$ as $n\to\infty$. The violation of \eqlink{deltapncnm} thus demonstrates network nonlocality but cannot certify FNN.

This does not contradict Ref.~\cite{Yang2026}, where nonlinear inequalities certify FQNN under the assumption that the other sources obey quantum theory. If the other sources can be arbitrary nonlocal no-signaling resources, the present family fails; hence, certifying FNN requires a different inequality.
\section{New set of Inequalities for arbitrary party and unbounded input scenario to exhibit FNN in TFTS network}\label{sec:linear}

We now consider the scenario in which each leaf party Alice$_{n,t}$,
$t\in[2^{n-1}]$, receives an input $x_{n,t}\in[m]$, each party
Alice$_{n-1,t}$, $t\in[2^{n-2}]$, receives an input
$x_{n-1,t}\in[3m]$, and every other party Alice$_{k,t}$,
$k\in[n-2]$, $t\in[2^{k-1}]$, receives an input $x_{k,t}\in[m]$. For
each input, the party measures the corresponding dichotomic observable
$A^{k,t}_{x_{k,t}}$. We propose the following linear network
inequality:\eqtop{Inm}
\begin{align}\label{Inm}
&(\mathcal{I}^{n,m})_{n\text{-}l}=\sum_{i=1}^{m}\Bigg\langle\Bigg(\prod_{k=1}^{n-2}\prod_{s=1}^{2^{k-1}}A^{k,s}_{i}\Bigg)\sum_{t=1}^{2^{n-2}}\Bigg(\prod_{\substack{t'=1\\ t'\neq t}}^{2^{n-2}}A^{n-1,t'}_{2m+i}\Bigg)\nonumber\\
&\qquad\times\Big[A^{n-1,t}_{i}\big(A^{n,2t-1}_{i}+A^{n,2t-1}_{i+1}\big)A^{n,2t}_{i}\nonumber\\
&\qquad\quad+A^{n-1,t}_{m+i}\,A^{n,2t-1}_{i}\big(A^{n,2t}_{i}+A^{n,2t}_{i+1}\big)\Big]\Bigg\rangle\nonumber\\
&\quad\le2^{n}(m-1)
\end{align}
        where $A^{n,t}_{m+1}=-A^{n,t}_1$. For any deterministic model, $\sum_{i=1}^{m}|A^{n,t}_{i}+A^{n,t}_{i+1}|\leq2m-2$, which in turn provides the local bound. The optimal quantum value is\eqtop{mnq}
\begin{equation}
\label{mnq}
(\mathcal{I}^{n,m})^{\mathrm{opt}}_Q=2^{n}m\cos\frac{\pi}{2m}
\end{equation}
which we derive with a sum-of-squares (SOS) approach, without assuming the dimension of the Hilbert space. The detailed derivation of the optimal quantum violation is provided in \applink{C}.

\subsection{Exhibiting FNN in TFTS}\label{sec:FNN}

In order to investigate whether the optimal quantum violation of the
network inequality in \eqlink{Inm} certifies FNN in a TFTS
network, we again consider the LNL model of \seclink{III}, with the two
classes of independent sources $S_p$ and $S_l$ defined there. Since only
the observables of the leaf parties appear in linear combinations in
\eqlink{Inm}, we first consider a local source belonging to the
class $S_l$. Without loss of generality, let us consider one of the
sources belonging to the class $S_l$, say $S_{n-1,1}$, to be a local
source characterized by the hidden variable $\lambda$, and allow all the
remaining sources in $S\setminus\{S_{n-1,1}\}$ to distribute physical
systems capable of producing arbitrary nonlocal no-signaling correlations upon
performing measurements on them.

As in \seclink{III}, each party that holds systems from more than one
source uses local randomness, independent of the sources, to select a
single input ($\log_2 m$ bits for $x_{k,t}\in[m]$ with $k\in[n-2]$, and
$\log_2 3m$ bits for $x_{n-1,t}\in[3m]$) and performs the corresponding
measurement on each of its systems. With the notation of \seclink{III} for the
individual measurement outcomes, the root party announces
$a_{1,1}=a^{1}_{1,1}\oplus a^{2}_{1,1}$, and Alice$_{k,t}$ with $1<k<n-1$
announces $a_{k,t}=a^{0}_{k,t}\oplus a^{1}_{k,t}\oplus a^{2}_{k,t}$.
Alice$_{n-1,t}$ announces
\begin{align*}
a_{n-1,t}=
\begin{cases}
a^{0}_{n-1,t}\oplus a^{1}_{n-1,t}\oplus a^{2}_{n-1,t}, & x_{n-1,t}\in[2m],\\[1mm]
a^{0}_{n-1,t}, & x_{n-1,t}\in\{2m+1,\dots,3m\},
\end{cases}
\end{align*}
since the inputs $2m+i$ occur only in those terms of
\eqlink{Inm} in which the two leaf parties adjacent to
Alice$_{n-1,t}$ do not appear. Each leaf party Alice$_{n,t}$ announces
the outcome $a_{n,t}$ of its measurement on the system received from
$S_{n-1,t}$. (For $n=2$, the root plays the role of Alice$_{n-1,1}$, has
$2m$ inputs and holds no outcome $a^{0}$.)

Hence, the joint probability distribution for the above LNL model
can be written as\eqtop{eq:LNL2_probability}
\begin{align}
P(\mathbf{a}|\mathbf{x})
=&\int d\lambda\,P(\lambda)
\sum_{\{a_{k,t}^{0},a_{k,t}^{1},a_{k,t}^{2}\}}^{\prime}
P(a_{n-1,1}^{1}|x_{n-1,1},\lambda)\,
P(a_{n,1}|x_{n,1},\lambda)
\nonumber\\
&\times
\prod_{\substack{
k\in[n-1],\,t\in[2^k]\\
(k,t)\neq(n-1,1)
}}
P_{\mathrm{NS}}\Big(
a_{k,\lceil t/2\rceil}^{j_t},a_{k+1,t}^{0}
\Big|
x_{k,\lceil t/2\rceil},x_{k+1,t}
\Big),
\label{eq:LNL2_probability}
\end{align}
where the primed summation and the index $j_t$ are as in
\eqlink{eq:LNL_probability}, and each $P_{\mathrm{NS}}$ satisfies the
no-signaling conditions of \eqlink{eq:NScond}.

The LNL model of \eqlink{eq:LNL2_probability} admits many
different strategies. Among all of them, the maximum value of
$(\mathcal{I}^{n,m})_{\mathrm{LNL}}$ is achieved by the following
strategy.

For the systems distributed by the sources belonging to the class
$S_p$, the measurements performed by the corresponding adjacent parties
yield perfectly correlated uniformly random outcomes,\eqtop{eq:NS2_internal}
\begin{align}
P_{\mathrm{NS}}\Big(
a_{k,\lceil t/2\rceil}^{j_t},a_{k+1,t}^{0}
\Big|
x_{k,\lceil t/2\rceil},x_{k+1,t}
\Big)
=
\begin{cases}
\dfrac{1}{2},
&
a_{k,\lceil t/2\rceil}^{j_t}
\oplus a_{k+1,t}^{0}=0,
\\[2mm]
0,&\text{otherwise},
\end{cases}
\label{eq:NS2_internal}
\end{align}
where $k\in[n-2]$ and $t\in[2^k]$.

For the systems distributed by the sources belonging to the class
$S_l\setminus\{S_{n-1,1}\}$, the correlations are\eqtop{eq:NS2_leaf}
\begin{align}
&P_{\mathrm{NS}}\Big(
a_{n-1,\lceil t/2\rceil}^{j_t},a_{n,t}
\Big|
x_{n-1,\lceil t/2\rceil},x_{n,t}
\Big)
\nonumber\\
&=
\begin{cases}
\dfrac{1}{2},
&
\tilde{x}_{n-1,\lceil t/2\rceil}-x_{n,t}<m-1,\;\;
a_{n-1,\lceil t/2\rceil}^{j_t}\oplus a_{n,t}=0,
\\[2mm]
\dfrac{1}{2},
&
\tilde{x}_{n-1,\lceil t/2\rceil}-x_{n,t}=m-1,\;\;
a_{n-1,\lceil t/2\rceil}^{j_t}\oplus a_{n,t}=1,
\\[2mm]
0,&\text{otherwise},
\end{cases}
\label{eq:NS2_leaf}
\end{align}
where $t\in[2^{n-1}]\setminus\{1\}$ and
$\tilde{x}\equiv\big((x-1)\bmod m\big)+1\in[m]$ denotes the input reduced
modulo $m$, so that the inputs $i$, $m+i$ and $2m+i$ all correspond to
$\tilde{x}=i$.

In both \eqlink{eq:NS2_internal} and \eqlink{eq:NS2_leaf},
each individual outcome is $0$ or $1$ with probability $\tfrac12$,
whatever the input of the other party; hence the no-signaling conditions of \eqlink{eq:NScond} are satisfied. Moreover, for $\tilde{x}_{n-1,\lceil t/2\rceil}=i$,
\eqlink{eq:NS2_leaf} gives perfect correlation with the leaf inputs $i$
and $i+1$ when $i<m$, whereas for $i=m$ it gives perfect correlation with
the leaf input $m$ and perfect anticorrelation with the leaf input $1$,
which compensates the sign in $A^{n,t}_{m+1}=-A^{n,t}_{1}$.

For the local source $S_{n-1,1}$, a deterministic strategy suffices, since
\eqlink{Inm} is linear: Alice$_{n,1}$ announces $a_{n,1}=0$ and
Alice$_{n-1,1}$ takes $a^{1}_{n-1,1}=0$ for every input.

With this strategy, each source belonging to $S_p$ contributes unity to
every term of \eqlink{Inm} according to
\eqlink{eq:NS2_internal}. Here \eqlink{Inm} consists of $2^{n-1}$ terms, one for
each leaf party,  each with algebraic maximum $2m$. For the local source
$S_{n-1,1}$, the outcomes of Alice$_{n,1}$ are fixed by $\lambda$; since
$A^{n,1}_{m+1}=-A^{n,1}_{1}$,  the corresponding value  is bounded by $2m-2$. This bound relies solely on the outcomes of Alice$_{n,1}$ being
determined by $\lambda$, and therefore holds irrespective of the
no-signaling correlations shared by the remaining sources and of the
way in which the other parties process their outcomes. Hence, the above strategy yields\eqtop{eq:LNL2_max}
\begin{align}
(\mathcal{I}^{n,m})^{\mathrm{max}}_{\mathrm{LNL}}=2^{n}m-2.
\label{eq:LNL2_max}
\end{align}
Since this is the maximum algebraic value attainable with a local source in $S_l$, no other such LNL model can provide a greater value. The optimal quantum value in \eqlink{mnq} therefore certifies all the sources in $S_l$ to be nonlocal, as required for FNN, whenever\eqtop{eq:nm_condition}
\begin{align}
n<1+\log_2\Big[\big(m-m\cos(\pi/2m)\big)^{-1}\Big].
\label{eq:nm_condition}
\end{align}
Hence, for any given $n$ there exists an $m$ satisfying
\eqlink{eq:nm_condition} (and, for $m>2$, vice versa), and any
value of $\mathcal{I}^{n,m}$ exceeding the bound in
\eqlink{eq:LNL2_max} certifies every source in $S_l$ to be nonlocal.
For $m\gg 1$, \eqlink{eq:nm_condition} reduces to $m>\pi^2\,2^{n-1}/8$, i.e., the required
number of measurements per party grows only linearly with the number of leaf
parties, $2^{n-1}$, and hence with the total number of parties, $2^n-1$.

The bound in \eqlink{eq:LNL2_max} holds whichever source of $S_l$ is local, even if sources of $S_p$ are local as well. However, if only sources of $S_p$ are local, the optimal quantum value can be reproduced, so that \eqlink{Inm} alone does not certify FNN. The sources must therefore be certified layer by layer. To test the sources $S_{K-1,t}$ with $K<n$, we consider the TFTS network formed by the first $K$ layers. The parties of the $K$th layer then act as leaf parties with $m$ inputs and measure only the systems received from $S_{K-1,t}$, and those of the $(K-1)$th layer use $3m$ inputs ($2m$ for $K=2$). The outcomes of the lower layers, $K<k\leq n$, are discarded. Owing to the independence of the sources, it makes no difference whether the sources $S_{K-1,t}$ are tested in the complete network or in this subnetwork, where they form the class $S_l$. As usual, the sources are assumed to be independent of the inputs, so the same sources are tested at every level.
\begin{theorem}\label{thm:FNN}
Let $\mathcal I^{K,m}$ be the functional of \eqlink{Inm} for the network formed by the first $K$ layers. If the observed statistics yield $2^Km-2<\mathcal I^{K,m}\leq2^Km\cos(\pi/2m)$ for all $K\in\{2,\dots,n\}$, they exhibit FNN. Such values are attainable in quantum theory whenever \eqlink{eq:nm_condition} holds.
\end{theorem}
\begin{proof}
Let us consider an arbitrary LNL model with a local source, which we take, without loss of generality, to be $S_{K-1,1}$, characterized by the hidden variable $\lambda$. In order to certify the sources $S_{K-1,t}$, we treat the $K$th layer as the leaf layer and discard the outcomes of all lower layers. For $K<n$, the systems that each Alice$_{K,t}$ receives from the succeeding sources $S_{K,2t-1}$ and $S_{K,2t}$ act only as local randomness at this level, since they are independent of the preceding source $S_{K-1,t}$ and uncorrelated with all other parties of the first $K$ layers.  The outcomes of Alice$_{K,1}$ are then determined by $\lambda$ and this local randomness, whereas those of the other parties Alice$_{K,t}$, $t\neq1$, depend on their respective sources $S_{K-1,t}$, which can produce arbitrary no-signaling correlations, including nonlocal ones such as those of \eqlink{eq:NS2_leaf}. Replacing $n$ by $K$ in \eqlink{eq:LNL2_max}, we obtain the maximum value for such a model, $(\mathcal I^{K,m})^{\mathrm{max}}_{\mathrm{LNL}}=2^Km-2$. Since every LNL model has a local source in at least one layer, none can exceed this value for all $K\in\{2,\dots,n\}$. Finally, if \eqlink{eq:nm_condition} holds, it also holds with $n$ replaced by any $K\le n$, implying that the optimal quantum value $(\mathcal I^{K,m})^{\mathrm{opt}}_{Q}=2^Km\cos(\pi/2m)$ exceeds $(\mathcal I^{K,m})^{\mathrm{max}}_{\mathrm{LNL}}$. Hence, if the observed statistics yield $(\mathcal I^{K,m})^{\mathrm{max}}_{\mathrm{LNL}}<\mathcal I^{K,m}\leq(\mathcal I^{K,m})^{\mathrm{opt}}_{Q}$ for all $K\in\{2,\dots,n\}$, FNN is certified.
\end{proof}

In practice, the tests can be performed in any order, for instance from $K=n$
towards the root, and certifying FNN requires all $n-1$ of them to be passed. Since \eqlink{eq:nm_condition} is less demanding for smaller $K$, the inner layers can be tested with fewer inputs. A value that does not exceed the bound is inconclusive, since it may result
from a local source or from noise. In that case FNN of the entire network is
not certified. The remaining levels can nevertheless still be tested, since
each level certifies the sources of its own layer independently of the
outcomes of the other tests.

    \section{Summary and Discussion}\label{sec:discussion}
In summary, we have proposed two families of inequalities for TFTS networks with an arbitrary number of layers and inputs, and derived their optimal quantum values independently of the dimension of the system. The optimal quantum value of the nonlinear family can always be simulated by an LNL model with a single local source, so that its violation does not certify FNN (\proplink{prop:nonlinear}). For the linear family, in contrast, no model with a local source in $S_l$ can reach the optimal quantum value whenever \eqlink{eq:nm_condition} holds. Applied layer by layer, this inequality certifies FNN of the complete network with $n-1$ tests (\thmlink{thm:FNN}). A test that is not passed indicates the layer that may contain a local source, although noise can have the same effect.

Our work certifies FNN in TFTS networks of arbitrary depth layer by layer, assuming neither the dimension of the systems nor that the other sources obey quantum theory. Earlier inequalities for trees detect network nonlocality, with two inputs per party~\cite{Yang2021} or for three layers of two-qubit systems~\cite{Yang2023EPJP}, whereas ours hold for any number of layers and inputs and address the stronger notion of FNN. In stars and chains, FNN has been certified with arbitrarily many inputs and two-outcome measurements~\cite{MunshiPRL}. The TFTS network also contains sources that connect only non-leaf parties, which \eqlink{Inm} alone does not certify; this motivates the layer-by-layer procedure. If all non-leaf parties are grouped into one, the network reduces to a star and the bounds of \eqlink{Inm} coincide with those of Ref.~\cite{MunshiPRL}; the star,
however, contains no sources between non-leaf parties, whose certification is
the new element here. General networks can be decomposed into chains and stars~\cite{Luo2024}, with at most three inputs per party but with joint measurements, which are not needed here. Since each chain or star includes at most two leaves of the TFTS network, at least $2^{n-2}$ of them have to be tested, which exceeds our $n-1$ tests for all $n\geq4$. For FQNN, trees have been certified with $n-1$ tests~\cite{Yang2026}, and more general topologies with a single inequality~\cite{Yang2026arXiv}, using two inputs per party. There, all sources obey quantum theory. With more inputs, our result holds even if all sources but one are arbitrary nonlocal no-signaling resources, and therefore implies FQNN as well. Our results thus go beyond Ref.~\cite{MunshiPRL}, which treats stars and chains, by certifying every source of a TFTS network of arbitrary depth, including those that connect only non-leaf parties, and beyond Ref.~\cite{Yang2026}, by not requiring the remaining sources to obey quantum theory. Finally, although separate bipartite Bell tests of each source would tolerate more noise, a single inequality here certifies all $2^{n-1}$ sources of the outermost layer at once, directly from the joint correlations of the network.

This certification is particularly strong, since the LNL model allows all sources except the local one to distribute arbitrary nonlocal no-signaling resources, including those stronger than quantum ones. Whenever \eqlink{eq:nm_condition} holds, the optimal quantum value nevertheless exceeds the maximum value of any such model with a local source in $S_l$. Our conclusion is therefore stronger than FQNN, where the remaining sources are restricted to quantum resources. Since the LNL model admits such powerful resources, the gap between the two values is small, and high-quality sources are required to observe the violation.

Altogether, we have shown that every source of a TFTS network of any depth can be certified to be nonlocal from the observed statistics, with a number of tests that grows only logarithmically with the number of parties: $n-1$ tests suffice for $2^n-1$ parties. Since each party measures its systems separately, with only two outcomes, a larger number of inputs requires only additional measurement settings and  no entangled joint measurement, which simplifies the experimental implementation. Our results thus pave the way for certifying nonlocality throughout large quantum networks.

Our results open several avenues for future research. First, the layer-by-layer procedure could be extended beyond two forks, to networks without closed loops in which each party has an arbitrary number of forks. Second, although the present inequality already rules out LNL models that include resources stronger than quantum ones, it would be interesting to search for inequalities with a larger gap between the LNL and quantum values. Finding them may be challenging, but they would make the certification more resistant to noise. Third, since FNN guarantees that no source in the network is classical, certified layers are promising for device-independent cryptographic tasks, such as key distribution and randomness generation. The layer-by-layer structure is well suited to this purpose, as it shows which layers are certified even if not all levels are satisfied. Quantifying the secure key or randomness that can be extracted from a certified layer is left for future work.
     
 \begin{acknowledgments}
This work is supported by the start-up fund and the 2026 Research Fund (1.250007.01, 1.260015.01) of Ulsan National Institute of Science and Technology (UNIST), Institute of Information and Communications Technology Planning and Evaluation (IITP) Grants (RS-2025-02283189), and National Research Foundation of Korea (RS-2025-25464492, RS-2026-25520808, RS-2025-02317602).
\end{acknowledgments}
\appendix

\begin{widetext}
    \section{Optimal quantum violation of the nonlinear inequality\texorpdfstring{ in \eqlink{deltapncnm}}{}}\label{A}

To find the optimal quantum value of the expression $(\Delta^{n,m})$ in \eqlink{deltapncnm}, we use an improved version of the sum-of-squares (SOS) approach, without imposing any restriction on the dimension of the Hilbert space. Since the expression in \eqlink{deltapncnm} contains the absolute value of each correlator, without loss of generality, we can relabel the measurement outcomes of the root party independently for each input $y$, such that $\langle J_y^{n,m}\rangle_Q\geq 0$. Indeed, replacing $A_y^{1,1}$ by $-A_y^{1,1}$ changes the sign of only the corresponding correlator, leaving the value of $(\Delta^{n,m})_Q$ unchanged.

For a fixed state and choice of observables, we consider a positive semidefinite operator $\gamma_{n,m}\geq 0$, which can be expressed as\eqtop{eq:appA1}
\begin{equation}
\langle\gamma_{n,m}\rangle_Q
=\sum_{y=1}^{2^{m-1}}
\frac{\omega_y^{n,m}}{2}
\langle\psi|
(M_y^{n,m})^\dagger M_y^{n,m}
|\psi\rangle,
\label{eq:appA1}
\end{equation}
where $\omega_y^{n,m}$ is a nonnegative number with $\omega_y^{n,m}=\prod_{t=1}^{2^{n-1}}\omega_y^{n,m,t}$. Keeping in mind the expression given in \eqlink{Inmi}, the vectors $M_y^{n,m}|\psi\rangle$ are suitably chosen as\eqtop{eq:appA2}
\begin{align}
M_y^{n,m}|\psi\rangle
=&\left[
\prod_{t=1}^{2^{n-1}}
\frac{1}{\omega_y^{n,m,t}}
\left(
\sum_{x_{n,t}=1}^{m}
(-1)^{z_{x_{n,t}}^y}A_{x_{n,t}}^{n,t}
\right)
-
\prod_{k=1}^{n-1}
\prod_{t=1}^{2^{k-1}}A_y^{k,t}
\right]|\psi\rangle
\nonumber\\
=&\left[
\prod_{t=1}^{2^{n-1}}
\frac{J_y^{n,m,t}}{\omega_y^{n,m,t}}
-
\prod_{k=1}^{n-1}
\prod_{t=1}^{2^{k-1}}A_y^{k,t}
\right]|\psi\rangle.
\label{eq:appA2}
\end{align}

Note that $\omega_y^{n,m,t}=\|J_y^{n,m,t}|\psi\rangle\|_2=\|\sum_{x_{n,t}=1}^{m}(-1)^{z_{x_{n,t}}^y}A_{x_{n,t}}^{n,t}|\psi\rangle\|_2$. Since each leaf party receives a system from a distinct independent source, the reduced state of the leaf parties is a product state. Consequently,
\begin{align*}
\left\langle
\prod_{t=1}^{2^{n-1}}
(J_y^{n,m,t})^2
\right\rangle_Q
=
\prod_{t=1}^{2^{n-1}}
\left\langle
(J_y^{n,m,t})^2
\right\rangle_Q
=
\prod_{t=1}^{2^{n-1}}
(\omega_y^{n,m,t})^2
=(\omega_y^{n,m})^2.
\end{align*}
Whenever $\omega_y^{n,m}=0$, the corresponding correlator vanishes and we set $M_y^{n,m}=0$.

Putting \eqlink{eq:appA2} in \eqlink{eq:appA1} and using the fact that $(A_y^{k,t})^2=\mathbb{I}$, we obtain, for each $y$,\eqtop{eq:appA3}
\begin{equation}
\frac{\omega_y^{n,m}}{2}
\langle\psi|
(M_y^{n,m})^\dagger M_y^{n,m}
|\psi\rangle
=
\omega_y^{n,m}
-\left|\left\langle J_y^{n,m}
\right\rangle_Q\right|
\geq 0.
\label{eq:appA3}
\end{equation}

Since each term in \eqlink{eq:appA1} is nonnegative, we have $|\langle J_y^{n,m}\rangle_Q|\leq\omega_y^{n,m}$. Taking the $2^{n-1}$th root of both sides and summing over all $y$, we obtain\eqtop{eq:appA4}
\begin{equation}
(\Delta^{n,m})_Q
=
\sum_{y=1}^{2^{m-1}}
\left|\left\langle J_y^{n,m}
\right\rangle_Q\right|^{1/2^{n-1}}
\leq
\sum_{y=1}^{2^{m-1}}
(\omega_y^{n,m})^{1/2^{n-1}}.
\label{eq:appA4}
\end{equation}
The equality holds when $\langle\gamma_{n,m}\rangle_Q=0$, i.e., $M_y^{n,m}|\psi\rangle=0$ for every $y$.

Using the generalized H\"older inequality in \eqlink{eq:holder}, we can write $\sum_{y=1}^{2^{m-1}}(\omega_y^{n,m})^{1/2^{n-1}}\leq\prod_{t=1}^{2^{n-1}}(\sum_{y=1}^{2^{m-1}}\omega_y^{n,m,t})^{1/2^{n-1}}$. Since $A_{x_{n,t}}^{n,t}$ are dichotomic observables, for a fixed $t$, the quantity $\omega_y^{n,m,t}$ can explicitly be written as\eqtop{eq:appA6}
\begin{equation}
\omega_y^{n,m,t}
=
\left[
m+
\sum_{1\leq i<j\leq m}
(-1)^{z_i^y+z_j^y}
\left\langle
\left\{
A_i^{n,t},A_j^{n,t}
\right\}
\right\rangle_Q
\right]^{1/2}.
\label{eq:appA6}
\end{equation}

Following the encoding scheme introduced in \seclink{sec:network}, we have $\sum_{y=1}^{2^{m-1}}(-1)^{z_i^y+z_j^y}=0$ for every $i\neq j$. Consequently, $\sum_{y=1}^{2^{m-1}}(\omega_y^{n,m,t})^2=2^{m-1}m$. Using the Cauchy--Schwarz inequality, we obtain
\begin{align*}
\sum_{y=1}^{2^{m-1}}\omega_y^{n,m,t}
\leq
\sqrt{
2^{m-1}
\sum_{y=1}^{2^{m-1}}
(\omega_y^{n,m,t})^2
}
=2^{m-1}\sqrt{m}.
\end{align*}

The above bound is attained when every pair of observables corresponding to a given leaf party anticommutes. We then have\eqtop{eq:appA7}
\begin{align}
(\Delta^{n,m})_Q
\leq
\sum_{y=1}^{2^{m-1}}
(\omega_y^{n,m})^{1/2^{n-1}}
\leq
\prod_{t=1}^{2^{n-1}}
\left(
\sum_{y=1}^{2^{m-1}}
\omega_y^{n,m,t}
\right)^{1/2^{n-1}}
\leq
\prod_{t=1}^{2^{n-1}}
\left(
2^{m-1}\sqrt{m}
\right)^{1/2^{n-1}}
=2^{m-1}\sqrt{m}.
\label{eq:appA7}
\end{align}

To demonstrate the attainability of the above bound, let each leaf party perform measurements of $m$ mutually anticommuting dichotomic observables, such that $\{A_i^{n,t},A_j^{n,t}\}=0$ for every $i\neq j$. Consequently, $(J_y^{n,m,t})^2=m\mathbb{I}$ and $\omega_y^{n,m,t}=\sqrt{m}$ for every $y$ and $t$.

Let each source belonging to the class $S_l$ distribute a maximally entangled state $|\phi_d^+\rangle$ whose local dimension $d$ admits $m$ mutually anticommuting observables, for instance $\lfloor m/2\rfloor$ copies of the two-qubit state $|\phi^+\rangle$. The parent party Alice$_{n-1,\lceil t/2\rceil}$ performs the measurement of the observable $(J_y^{n,m,t})^T/\sqrt{m}$ on the system received from the source $S_{n-1,t}$, where the transpose is taken in the Schmidt basis. Furthermore, each source belonging to the class $S_p$ distributes a maximally entangled state of arbitrary local dimension, and the two adjacent parties measure suitable dichotomic observables $B$ and $B^T$ on their respective systems, such that $\langle B\otimes B^T\rangle=1$. For instance, they may share copies of $|\phi^+\rangle$ and measure $\sigma_z$ on each of them, the outcome being the product of the individual ones. Each root and intermediate party performs the measurement of the tensor product of its corresponding subsystem observables.

Using the identity $(O\otimes\mathbb{I})|\phi_d^+\rangle=(\mathbb{I}\otimes O^T)|\phi_d^+\rangle$, we obtain $M_y^{n,m}|\psi\rangle=0$ for every $y$. Since all the quantities $\omega_y^{n,m,t}$ are equal to $\sqrt{m}$, both the generalized H\"older and Cauchy--Schwarz inequalities are also saturated.

This shows that $(\Delta^{n,m})_Q^{\mathrm{opt}}=2^{m-1}\sqrt{m}$, thereby establishing the optimal quantum violation of the family of network inequalities given in \eqlink{deltapncnm}, independently of the dimension of the Hilbert space.

  \section{Optimal quantum violation of the linear inequality\texorpdfstring{ in \eqlink{Inm}}{}}\label{C}
To find the optimal quantum value of the expression $(\mathcal{I}^{n,m})$ in \eqlink{Inm}, we first rewrite $(\mathcal{I}^{n,m})$ as follows:
\ba (\mathcal{I}^{n,m})=\sum\limits _{i=1}^m(\mathcal{I}^{n,m}_{n,i}) \ea 
where
\begin{align}
\mathcal{I}^{n,m}_{n,i} =
\Bigg(\prod_{k=1}^{n-2}\prod_{s=1}^{2^{k-1}} A^{k,s}_{i}\Bigg)
\sum_{t=1}^{2^{n-2}}
\Bigg(\prod_{\substack{t'=1\\ t'\neq t}}^{2^{n-2}} A^{n-1,t'}_{2m+i}\Bigg)
\Big[A^{n-1,t}_{i}\big(A^{n,2t-1}_{i}+A^{n,2t-1}_{i+1}\big)A^{n,2t}_{i}
+A^{n-1,t}_{m+i}\,A^{n,2t-1}_{i}\big(A^{n,2t}_{i}+A^{n,2t}_{i+1}\big)\Big],
\qquad A^{n,t}_{m+1}=-A^{n,t}_{1}.
\end{align}

For optimization, we use an improved version of  sum-of-squares (SOS) approach,  so that, $(\mathcal{I}^{n,m})_{Q}\leq \beta'^{n,m}$  for all possible quantum states $\rho_{k',t'}$  and measurement operators $A^{k,t}_{x_{k,t}}$. This is equivalent to showing that there is a positive semi-definite operator $\Gamma^{n,m}\geq 0$, which can be expressed as $\langle \Gamma^{n,m}\rangle_{Q}=-(\mathcal{I}^{n,m})_{Q}+\beta'^{n,m}$. This can be proven by considering a set of suitable vectors $L^{n,m}_{n,t,i}|\psi\rangle$  such that\eqtop{gammanm} \begin{equation}
\label{gammanm}
\langle\Gamma^{n,m}\rangle_{Q}=\sum_{t=1}^{2^{n-2}}\sum_{i=1}^m\bigg[\frac{(\nu^{n,m}_{i})_{A^{n,2t-1}}}{2}\langle\psi|(L^{n,m,1}_{n,t,i})^{\dagger}L^{n,m,1}_{n,t,i}|\psi\rangle+\frac{(\nu^{n,m}_{i})_{A^{n,2t}}}{2}\langle\psi|(L^{n,m,2}_{n,t,i})^{\dagger}L^{n,m,2}_{n,t,i}|\psi\rangle\bigg]
\end{equation}
where $(\nu^{n,m}_{i})_{A^{n,t}}$s  are suitable nonnegative numbers that will be specified soon. We choose\eqtop{Lnm}   \begin{align}\label{Lnm}
L^{n,m,1}_{n,t,i}|\psi\rangle &=
\Bigg[\frac{A^{n,2t-1}_{i}+A^{n,2t-1}_{i+1}}{(\nu^{n,m}_{i})_{A^{n,2t-1}}}\,A^{n,2t}_{i}
-\Bigg(\prod_{k=1}^{n-2}\prod_{s=1}^{2^{k-1}} A^{k,s}_{i}\Bigg)
\Bigg(\prod_{\substack{t'\in[2^{n-2}]\\ t'\neq t}} A^{n-1,t'}_{2m+i}\Bigg)
A^{n-1,t}_{i}\Bigg]|\psi\rangle \nonumber\\
L^{n,m,2}_{n,t,i}|\psi\rangle &=
\Bigg[A^{n,2t-1}_{i}\,\frac{A^{n,2t}_{i}+A^{n,2t}_{i+1}}{(\nu^{n,m}_{i})_{A^{n,2t}}}
-\Bigg(\prod_{k=1}^{n-2}\prod_{s=1}^{2^{k-1}} A^{k,s}_{i}\Bigg)
\Bigg(\prod_{\substack{t'\in[2^{n-2}]\\ t'\neq t}} A^{n-1,t'}_{2m+i}\Bigg)
A^{n-1,t}_{m+i}\Bigg]|\psi\rangle
\end{align} 
with $(\nu^{n,m}_{i})_{A^{n,t}}=||(A^{n,t}_{i}+A^{n,t}_{i+1})|\psi\rangle_{A^{n,t}A^{n-1,\lceil t/2\rceil}}||_{2}=\sqrt{2+\langle\{{A}^{n,t}_{i},{A}^{n,t}_{i+1}\}\rangle}, \forall t\in[2^{n-1}].$ Whenever $(\nu^{n,m}_{i})_{A^{n,t}}=0$, the corresponding term of $\mathcal{I}^{n,m}$ vanishes and we set the corresponding vector in \eqlink{Lnm} to zero.
 Substituting \eqlink{Lnm} in   \eqlink{gammanm}, we get\eqtop{gamma11} 	
\begin{equation}
\label{gamma11}
\langle\Gamma^{n,m}\rangle_{Q}=-(\mathcal{I}^{n,m})_{Q}+\bigg(\sum_{i\in[m],t\in[2^{n-2}]}\Big[(\nu^{n,m}_{i})_{A^{n,2t-1}}+(\nu^{n,m}_{i})_{A^{n,2t}}\Big]\bigg)
\end{equation}

 It is evident from Eq.~(\ref{gamma11}) that the optimal value of
$(\mathcal{I}^{n,m})_Q$ is achieved when
$\langle\Gamma^{n,m}\rangle_Q=0$ and the sum of the
$(\nu_i^{n,m})_{A^{n,t}}$ is maximized simultaneously.
This, in turn, provides,
 \ba (\mathcal{I}^{n,m})_{Q}^{\mathrm{opt}}=\max_{A^{n,t}_i}\sum_{i\in[m],t\in[2^{n-1}]}(\nu^{n,m}_{i})_{A^{n,t}}\ea 
It remains to maximize this sum for each leaf party. Using the Cauchy--Schwarz inequality, we obtain\eqtop{eq:appCS}
\begin{equation}
\sum_{i=1}^{m}(\nu^{n,m}_{i})_{A^{n,t}}\leq\sqrt{m\sum_{i=1}^{m}\big[(\nu^{n,m}_{i})_{A^{n,t}}\big]^2}=\sqrt{m\Big(2m+\sum_{i=1}^{m}\langle\{A^{n,t}_{i},A^{n,t}_{i+1}\}\rangle\Big)}.
\label{eq:appCS}
\end{equation}
For each leaf party, this is exactly the expression maximized in Refs.~\cite{MunshiPRL,Paul2026}, without assuming the dimension of the system. The explicit derivation for an arbitrary number of inputs is given in Ref.~\cite{Paul2026}. Following the same procedure, we get $\langle\{A^{n,t}_i,A^{n,t}_{i+1}\}\rangle=2\cos\frac{\pi}{m}$, i.e., $(\nu^{n,m}_i)_{A^{n,t}}=2\cos\frac{\pi}{2m}$ for every $i\in[m]$, and hence 
\ba \bigg[\sum_{i\in[m]}(\nu^{n,m}_{i})_{A^{n,t}}\bigg]_{\max}=2m\cos\frac{\pi}{2m} \ea
 which in turn provides that 
 \ba (\mathcal{I}^{n,m})_{Q}^{\mathrm{opt}}=2^{n}m\cos\frac{\pi}{2m}\ea 

\subsubsection{Explicit example of states and observables for two-qubit systems}
This value is attained, for example, when every source distributes the two-qubit
state $|\phi^{+}\rangle$ and the parties measure, with
$O(\theta)\equiv\cos\theta\,\sigma_x+\sin\theta\,\sigma_z$,
\begin{align}
&A^{1,1}_{i}=O(\theta_i)^{\otimes 2}\ \ (n\geq3),\qquad
A^{k,s}_{i}=O(\theta_i)^{\otimes 3}\ \ (1<k<n-1),\qquad
A^{n,t}_{i}=O(\theta'_i),\nonumber\\
&A^{n-1,t}_{i}=O(\theta_i)\otimes O(\bar\theta_i)\otimes O(\theta'_i),\quad
A^{n-1,t}_{m+i}=O(\theta_i)\otimes O(\theta'_i)\otimes O(\bar\theta_i),\quad
A^{n-1,t}_{2m+i}=O(\theta_i)\otimes \mathbb{I}\otimes \mathbb{I},
\end{align}
where $\theta_i=i\pi/m$, $\theta'_i=(i-1)\pi/m$ and
$\bar\theta_i=(2i-1)\pi/2m$ for $i\in[m]$, and the three factors of
$A^{n-1,t}$ act on the systems received from $S_{n-2,t}$,
$S_{n-1,2t-1}$ and $S_{n-1,2t}$, respectively (for $n=2$ the first
factor is absent). For $n=3$ and $m=5$ these reduce to \eqlink{obs35}.

\section{Detailed derivation for an explicit example of the linear inequality: $n=3$ and $m=5$}\label{B}
\begin{figure}[]\centering
		{{\figtop{FIG. 3}{\includegraphics[width=0.5\linewidth]{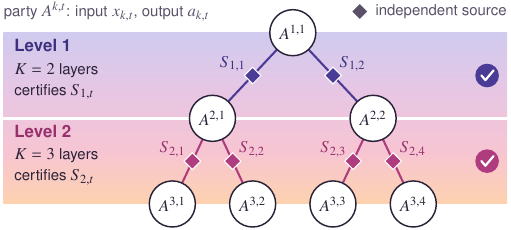}}}}
		\caption{TFTS network for $n=3$}
		\label{FIG. 3}\end{figure}
As an illustration of \applink{C}, we now consider the linear inequality in \eqlink{Inm} for $n=3$ and $m=5$. Let us consider that each of the parties Alice$_{k,t}$ (for $k\in[3]$, $t\in[2^{k-1}]$)
receives the input $x_{k,t}$, where $x_{1,1}\in[5]$ for the root, $x_{2,t}\in[15]$ for
the parties of the second layer and $x_{3,t}\in[5]$ for the leaf parties, and performs
the dichotomic measurement $A^{k,t}_{x_{k,t}}$ correspondingly, to obtain the outcome
$a_{k,t}\in\{0,1\}$.
We consider the TFTS network with $n=3$ layers shown in \figlink{FIG. 3}. As defined in \seclink{III} of the main text, the set of sources is $S=S_p\cup S_l$ where $S_p=\{S_{1,1}, S_{1,2} \}$ and $S_l=\{S_{2,1}, S_{2,2}, S_{2,3}, S_{2,4} \}$.  The explicit form of the inequality can be written as\eqtop{inq3,5} 
\begin{alignat}{5}
\label{inq3,5}
(\mathcal{I}^{3,5})_{n\text{-}l}={}&\phantom{{}+{}}\langle A^{1,1}_1\big[&&A^{2,1}_1A^{2,2}_{11}(A^{3,1}_1+A^{3,1}_2)A^{3,2}_1&&{}+A^{2,1}_6A^{2,2}_{11}A^{3,1}_1(A^{3,2}_1+A^{3,2}_2)&&{}+A^{2,2}_1A^{2,1}_{11}(A^{3,3}_1+A^{3,3}_2)A^{3,4}_1&&{}+A^{2,2}_6A^{2,1}_{11}A^{3,3}_1(A^{3,4}_1+A^{3,4}_2)\big]\nonumber\\
&{}+A^{1,1}_2\big[&&A^{2,1}_2A^{2,2}_{12}(A^{3,1}_2+A^{3,1}_3)A^{3,2}_2&&{}+A^{2,1}_7A^{2,2}_{12}A^{3,1}_2(A^{3,2}_2+A^{3,2}_3)&&{}+A^{2,2}_2A^{2,1}_{12}(A^{3,3}_2+A^{3,3}_3)A^{3,4}_2&&{}+A^{2,2}_7A^{2,1}_{12}A^{3,3}_2(A^{3,4}_2+A^{3,4}_3)\big]\nonumber\\
&{}+A^{1,1}_3\big[&&A^{2,1}_3A^{2,2}_{13}(A^{3,1}_3+A^{3,1}_4)A^{3,2}_3&&{}+A^{2,1}_8A^{2,2}_{13}A^{3,1}_3(A^{3,2}_3+A^{3,2}_4)&&{}+A^{2,2}_3A^{2,1}_{13}(A^{3,3}_3+A^{3,3}_4)A^{3,4}_3&&{}+A^{2,2}_8A^{2,1}_{13}A^{3,3}_3(A^{3,4}_3+A^{3,4}_4)\big]\nonumber\\
&{}+A^{1,1}_4\big[&&A^{2,1}_4A^{2,2}_{14}(A^{3,1}_4+A^{3,1}_5)A^{3,2}_4&&{}+A^{2,1}_9A^{2,2}_{14}A^{3,1}_4(A^{3,2}_4+A^{3,2}_5)&&{}+A^{2,2}_4A^{2,1}_{14}(A^{3,3}_4+A^{3,3}_5)A^{3,4}_4&&{}+A^{2,2}_9A^{2,1}_{14}A^{3,3}_4(A^{3,4}_4+A^{3,4}_5)\big]\nonumber\\
&{}+A^{1,1}_5\big[&&A^{2,1}_5A^{2,2}_{15}(A^{3,1}_5-A^{3,1}_1)A^{3,2}_5&&{}+A^{2,1}_{10}A^{2,2}_{15}A^{3,1}_5(A^{3,2}_5-A^{3,2}_1)&&{}+A^{2,2}_5A^{2,1}_{15}(A^{3,3}_5-A^{3,3}_1)A^{3,4}_5&&{}+A^{2,2}_{10}A^{2,1}_{15}A^{3,3}_5(A^{3,4}_5-A^{3,4}_1)\big]\rangle\nonumber\\
\leq{}&32
\end{alignat}
    To optimize $(\mathcal{I}^{3,5})_Q$, we consider  that $(\mathcal{I}^{3,5})_{Q}\leq \beta^{3,5}$  where $\beta^{3,5}$ is an upper bound of $(\mathcal{I}^{3,5})_{Q}$.   This is equivalent to showing that there is a positive semidefinite operator $ \Gamma^{3,5}\geq 0$ which can be expressed as $\langle \Gamma^{3,5}\rangle_Q=-(\mathcal{I}^{3,5})_{Q}+\beta^{3,5}$.	For simplicity,  we first rearrange the terms in \eqlink{inq3,5} as follows: 
\begin{equation}
(\mathcal{I}^{3,5})=\sum_{i=1}^{5}\mathcal{I}^{3,5}_{3,i}
\end{equation}
    where
\begin{gather}
\mathcal{I}^{3,5}_{3,i}=A^{1,1}_i\big[A^{2,1}_iA^{2,2}_{10+i}(A^{3,1}_i+A^{3,1}_{i+1})A^{3,2}_i+A^{2,1}_{5+i}A^{2,2}_{10+i}A^{3,1}_i(A^{3,2}_i+A^{3,2}_{i+1})+A^{2,2}_iA^{2,1}_{10+i}(A^{3,3}_i+A^{3,3}_{i+1})A^{3,4}_i+A^{2,2}_{5+i}A^{2,1}_{10+i}A^{3,3}_i(A^{3,4}_i+A^{3,4}_{i+1})\big],\nonumber\\
A^{3,t}_{6}=-A^{3,t}_1
\end{gather}
 \subsection{Dimension-independent derivation of the optimal quantum violation}\label{nm35}
  To optimize $(\mathcal{I}^{3,5})$,   we consider a set of suitable operators  $L^{3,5}_{3,t,i}$,   which are polynomial functions of   $A^{k,t}_{x_{k,t}}$,  so that,\eqtop{gamma1}
\begin{equation}
\label{gamma1}
\langle\Gamma^{3,5}\rangle_{Q}=\sum_{t=1}^4\sum_{i=1}^5\frac{(\nu^{3,5}_{i})_{A^{3,t}}}{2}\langle\psi|(L^{3,5}_{3,t,i})^{\dagger}L^{3,5}_{3,t,i}|\psi\rangle
\end{equation}
where $(\nu^{3,5}_{i})_{A^{3,t}}$  are suitable nonnegative numbers that will be specified soon. We choose\eqtop{nABC}  
\begin{alignat}{2}
L^{3,5}_{3,1,i}|\psi\rangle&=\bigg(\frac{A^{3,1}_i+A^{3,1}_{i+1}}{(\nu^{3,5}_{i})_{A^{3,1}}}A^{3,2}_i-A^{1,1}_iA^{2,1}_iA^{2,2}_{10+i}\bigg)|\psi\rangle,&\qquad
L^{3,5}_{3,2,i}|\psi\rangle&=\bigg(A^{3,1}_i\frac{A^{3,2}_i+A^{3,2}_{i+1}}{(\nu^{3,5}_{i})_{A^{3,2}}}-A^{1,1}_iA^{2,1}_{5+i}A^{2,2}_{10+i}\bigg)|\psi\rangle,\nonumber\\
\label{nABC}
L^{3,5}_{3,3,i}|\psi\rangle&=\bigg(\frac{A^{3,3}_i+A^{3,3}_{i+1}}{(\nu^{3,5}_{i})_{A^{3,3}}}A^{3,4}_i-A^{1,1}_iA^{2,2}_iA^{2,1}_{10+i}\bigg)|\psi\rangle,&\qquad
L^{3,5}_{3,4,i}|\psi\rangle&=\bigg(A^{3,3}_i\frac{A^{3,4}_i+A^{3,4}_{i+1}}{(\nu^{3,5}_{i})_{A^{3,4}}}-A^{1,1}_iA^{2,2}_{5+i}A^{2,1}_{10+i}\bigg)|\psi\rangle
\end{alignat}
	with $(\nu^{3,5}_{i})_{A^{3,t}}=||(A^{3,t}_{i}+A^{3,t}_{i+1})|\psi\rangle_{A^{3,t}A^{2,\lceil t/2\rceil}}||_{2}=\sqrt{2+\langle\{{A}^{3,t}_{i},{A}^{3,t}_{i+1}\}\rangle}, \forall t\in[4].$ Whenever $(\nu^{3,5}_{i})_{A^{3,t}}=0$, the corresponding term of $\mathcal{I}^{3,5}$ vanishes and we set $L^{3,5}_{3,t,i}=0$.
 Substituting \eqlink{nABC} in   \eqlink{gamma1}, we get\eqtop{gamma111} 	
\begin{equation}
\label{gamma111}
\langle\Gamma^{3,5}\rangle_{Q}=-(\mathcal{I}^{3,5})_{Q}+\bigg(\sum_{i\in[5],t\in[4]}(\nu^{3,5}_{i})_{A^{3,t}}\bigg)
\end{equation}

 As in Appendix~\ref{C}, the optimal value of $(\mathcal{I}^{3,5})_Q$ is
attained when the sum in \eqlink{gamma111} is maximized and
$\langle\Gamma^{3,5}\rangle_Q=0$ simultaneously.
Hence, we obtain\eqtop{SQopt}
\begin{align}
\label{SQopt}
(\mathcal{I}^{3,5})_{Q}^{\mathrm{opt}}=\max_{A^{3,t}_i,t\in[4],i\in[5]}\sum_{t=1}^4\bigg[&\sqrt{2+\langle\{A^{3,t}_{1},A^{3,t}_{2}\}\rangle}+\sqrt{2+\langle\{A^{3,t}_{2},A^{3,t}_{3}\}\rangle}+\sqrt{2+\langle\{A^{3,t}_{3},A^{3,t}_{4}\}\rangle}\nonumber\\
&+\sqrt{2+\langle\{A^{3,t}_{4},A^{3,t}_{5}\}\rangle}+\sqrt{2-\langle\{A^{3,t}_{5},A^{3,t}_{1}\}\rangle}\,\bigg]
\end{align}
 We derive the optimal quantum value by using the following steps. Using the  inequality\eqtop{cnvx}
\begin{equation}
\label{cnvx}
\sum_{j=1}^{m}f_j\leq\sqrt{m\sum\nolimits_{j=1}^{m}(f_j)^2},\quad\forall f_j\geq 0
\end{equation}
we get
\begin{align*}
(\mathcal{I}^{3,5})_{Q}^{\mathrm{opt}}&\leq\max_{A^{3,t}_i,i\in[5],t\in[4]}\sum_{t=1}^4\sqrt{5\Big[10+\langle\{A^{3,t}_2,(A^{3,t}_1+A^{3,t}_3)\}\rangle+\langle\{A^{3,t}_4,(A^{3,t}_3+A^{3,t}_5)\}\rangle-\langle\{A^{3,t}_1,A^{3,t}_5\}\rangle\Big]}\\
&\equiv\max_{A^{3,t}_i,i\in[5],t\in[4]}\sum_{t=1}^4\sqrt{5(10+\tau_5)}
\end{align*}
where
\begin{equation}
\tau_5=\langle\{A^{3,t}_2,(A^{3,t}_1+A^{3,t}_3)\}\rangle+\langle\{A^{3,t}_4,(A^{3,t}_3+A^{3,t}_5)\}\rangle-\langle\{A^{3,t}_1,A^{3,t}_5\}\rangle
\end{equation}

 For maximization, we use the Cauchy--Schwarz inequality, with equality for $A^{3,t}_2=(A^{3,t}_1+A^{3,t}_3)/(\nu_5)_{A^{3,t}}$ and $A^{3,t}_4=(A^{3,t}_3+A^{3,t}_5)/(\nu'_5)_{A^{3,t}}$, where $(\nu_5)_{A^{3,t}}=\sqrt{2+\langle\{A^{3,t}_1,A^{3,t}_3\}\rangle}$ and $ (\nu'_5)_{A^{3,t}}=\sqrt{2+\langle\{A^{3,t}_3,A^{3,t}_5\}\rangle}$. We get
\begin{align}
\tau_5&\leq 2\sqrt{2+\langle\{A^{3,t}_1,A^{3,t}_3\}\rangle}+2\sqrt{2+\langle\{A^{3,t}_3,A^{3,t}_5\}\rangle}-\langle\{A^{3,t}_1,A^{3,t}_5\}\rangle\nonumber\\
&\leq 2\sqrt{2\big(4+\langle\{(A^{3,t}_1+A^{3,t}_5),A^{3,t}_3\}\rangle\big)}-\langle\{A^{3,t}_1,A^{3,t}_5\}\rangle
\end{align}
Using the Cauchy--Schwarz inequality again, with equality for $A^{3,t}_3=(A^{3,t}_1+A^{3,t}_5)/(\nu''_5)_{A^{3,t}}$, where $(\nu''_5)_{A^{3,t}}=\sqrt{2+\langle\{A^{3,t}_1,A^{3,t}_5\}\rangle}$, we write
\begin{equation}
\tau_5\leq 2\sqrt{2\Big(4+2\sqrt{2+\langle\{A^{3,t}_1,A^{3,t}_5\}\rangle}\Big)}-\langle\{A^{3,t}_1,A^{3,t}_5\}\rangle
\end{equation}
 
 The maximization of $\tau_5$ provides the optimization  condition  $\langle\{A^{3,t}_1,A^{3,t}_5\}\rangle=-(\sqrt{5}+1)/2$ which implies $(\nu''_5)_{A^{3,t}}=\sqrt{2+\lan\{A^{3,t}_1,A^{3,t}_5\}\ran}=(\sqrt{5}-1)/2$. Hence, we get $A^{3,t}_3=2(A^{3,t}_1+A^{3,t}_5)/(\sqrt{5}-1)$. Pre-multiplying and post-multiplying $A^{3,t}_3$ by $A^{3,t}_1$, we get $\lan\{A^{3,t}_1,A^{3,t}_3\}\ran=(\sqrt{5}-1)/2$. Similarly, pre-multiplying and post-multiplying $A^{3,t}_3$ by $A^{3,t}_5$, we get $\lan\{A^{3,t}_3,A^{3,t}_5\}\ran=(\sqrt{5}-1)/2$. This in turn provides    $(\nu_5)_{A^{3,t}}=(\nu'_5)_{A^{3,t}}=(\sqrt{5}+1)/2$. Following the above approach for $A^{3,t}_2$ and $A^{3,t}_4$,  we have found $\lan\{A^{3,t}_1,A^{3,t}_2\}\ran=\lan\{A^{3,t}_2,A^{3,t}_3\}\ran=\lan\{A^{3,t}_3,A^{3,t}_4\}\ran=\lan\{A^{3,t}_4,A^{3,t}_5\}\ran=(\sqrt{5}+1)/2$. Since the observables are given by $A^{3,t}_2=2(A^{3,t}_1+A^{3,t}_3)/(\sqrt{5}+1)$ and $A^{3,t}_4=2(A^{3,t}_3+A^{3,t}_5)/(\sqrt{5}+1)$, we also found that $\lan\{A^{3,t}_2,A^{3,t}_4\}\ran=-\lan\{A^{3,t}_1,A^{3,t}_4\}\ran=-\lan\{A^{3,t}_2,A^{3,t}_5\}\ran=(\sqrt{5}-1)/2,$  and $(\nu^{3,5}_i)_{A^{3,t}}=\sqrt{ (5 + \sqrt{5})/2}=2\cos\frac{\pi}{10}, \forall i\in[5],t\in[4]$. Putting all the above values, we finally get 
\ba\na
\max_{A^{3,t}_i,i\in[5]}\sqrt{5(10+\tau_5)}&=&\sqrt{2+\langle\{A^{3,t}_{1},A^{3,t}_{2}\}\rangle}+\sqrt{2+\langle\{A^{3,t}_{2},A^{3,t}_{3}\}\rangle}+\sqrt{2+\langle\{A^{3,t}_{3},A^{3,t}_{4}\}\rangle}+\sqrt{2+\langle\{A^{3,t}_{4},A^{3,t}_{5}\}\rangle}+\sqrt{2-\langle\{A^{3,t}_{5},A^{3,t}_{1}\}\rangle}\\&=&10\cos\frac{\pi}{10},\quad\forall t\in[4]
\ea

Putting it in \eqlink{SQopt}, we obtain  $(\mathcal{I}^{3,5})_{Q}^{\mathrm{opt}}=40\cos\frac{\pi}{10}$. The optimal quantum violation is obtained without any constraint on the dimension of the system.  
\subsubsection{Explicit example of states and observables for two-qubit systems}

Let us consider two-qubit systems, where each source shares the state $|\phi^+\rangle$. A suitable set of observables is given as follows:\eqtop{obs35}
\begin{equation}\label{obs35}
\begin{gathered}
A^{1,1}_{i}=O(\theta_i)^{\otimes 2},\quad
A^{3,t'}_{i}=O(\theta'_i),\quad
A^{2,t}_{10+i}=O(\theta_i)\otimes \mathbb{I}_2\otimes \mathbb{I}_2,\quad 
A^{2,t}_{i}=O(\theta_i)\otimes O(\bar{\theta}_i)\otimes O(\theta'_i),\quad
A^{2,t}_{5+i}=O(\theta_i)\otimes O(\theta'_i)\otimes O(\bar{\theta}_i),\\O(\theta)\equiv\cos\theta\,\sigma_x+\sin\theta\,\sigma_z,\quad
\theta_i=\pi i/5,\quad \theta'_i=(i-1)\pi/5,\quad \bar{\theta}_i=(2i-1)\pi/10,\quad \forall i\in[5],\  t\in[2], \ t'\in[4]
\end{gathered}
\end{equation}

\subsection{Certification of the sources $S_{2,t}$}
In order to demonstrate, first  let us consider an LNL model where only one of the sources of $S_l$ is local, with hidden variable $\lambda$. Without loss of generality, let us assume  $S_{2,1}$ is the local source and all others are nonlocal no-signaling sources.  The  correlation generated by the source $S_{1,t\in[2]}\in S_p$ and shared between the parties Alice$_{1,\lceil t/2\rceil}$ and Alice$_{2,t}$ is given by\eqtop{nPRprev} 
\begin{equation}
\label{nPRprev}
P_{\mathrm{NS}}(a^{j_t}_{1,\lceil t/2\rceil},a^{0}_{2,t}|x_{1,\lceil t/2\rceil},x_{2,t})=
\begin{cases}
\frac{1}{2},&a^{j_t}_{1,\lceil t/2\rceil}\oplus a^{0}_{2,t}=0,\\
0,&\text{otherwise}
\end{cases}
\end{equation}
The source $S_{2,t=2,3,4}$ generates nonlocal no-signaling correlations between Alice$_{2,\lceil t/2\rceil}$ and Alice$_{3,t}$ such that     the  probability $P_{\mathrm{NS}}(a^{j_t}_{2,\lceil t/2\rceil},a_{3,t}|x_{2,\lceil t/2\rceil},x_{3,t})$, satisfying the no-signaling conditions of \eqlink{eq:NScond}, is   given by 
\ba P_{\mathrm{NS}}(a^{j_t}_{2,\lceil t/2\rceil}, a_{3,t}|x_{2,\lceil t/2\rceil}, x_{3,t}) =
\begin{cases}
\frac{1}{2}, & \tilde{x}_{2,\lceil t/2\rceil} - x_{3,t} < 4,\; a^{j_t}_{2,\lceil t/2\rceil}\oplus a_{3,t} = 0\\
\frac{1}{2}, & \tilde{x}_{2,\lceil t/2\rceil} - x_{3,t} = 4,\; a^{j_t}_{2,\lceil t/2\rceil}\oplus a_{3,t} = 1\\
0, & \text{otherwise}
\end{cases}\ea
where $\tilde{x}$ is the reduced input defined below
\eqlink{eq:NS2_leaf}, here with $m=5$. For the local source $S_{2,1}$, as in \seclink{sec:linear}, Alice$_{3,1}$ announces $a_{3,1}=0$ and Alice$_{2,1}$ takes $a^{1}_{2,1}=0$ for every input. We then get $\mathcal{I}^{3,5}_{3,i}=8$ for $i\in[4]$ and
$\mathcal{I}^{3,5}_{3,5}=6$, which gives
$(\mathcal{I}^{3,5})^{\mathrm{max}}_{\mathrm{LNL}}=38<(\mathcal{I}^{3,5})^{\mathrm{opt}}_{Q}$. Hence, any value above $38$ rules out every LNL model with a local source in $S_l$, i.e., all sources of $S_l$ are certified to be nonlocal.

However, the sources of $S_l$ and $S_p$ play different roles in \eqlink{inq3,5}. The sources of $S_p$ only have to provide perfectly correlated outcomes, as in \eqlink{nPRprev}, which a local source can also produce by means of shared randomness. Hence, if the local source belongs to the class $S_p$ instead of $S_l$, the optimal quantum value can still be reproduced, and this test alone does not certify FNN. It therefore remains to rule out the LNL models in which $S_{1,1}$ or $S_{1,2}$ is local. This requires a second test, in which these two sources play the role of the leaf sources.

\subsection{Certification of the sources $S_{1,t}$}
\begin{figure}[]\centering
		{{\figtop{FIG. 4}{\includegraphics[width=0.5\linewidth]{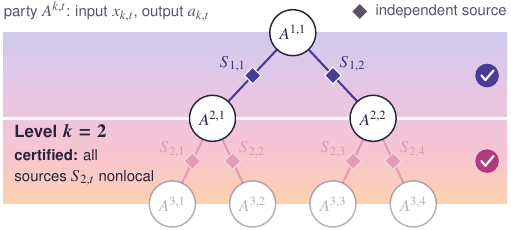}}}}
		\caption{Subnetwork for the TFTS network (for $n=3$) to certify level $k=1$}
		\label{FIG. 4}\end{figure}

To certify the sources $S_{1,1}$ and $S_{1,2}$, we perform the same
test on the subnetwork formed by the first two layers, shown in
\figlink{FIG. 4}, i.e., in the notation of \thmlink{thm:FNN}, we replace $n=3$ by $K=2$ and keep $m=5$. Since the sources are independent, their nature is the same
whether the complete network or the subnetwork is considered. In the
subnetwork, both sources belong to the class of leaf sources,
$S'_l=\{S_{1,1},S_{1,2}\}$, and $S'_p=\emptyset$. Accordingly,
Alice$_{2,1}$ and Alice$_{2,2}$ act as leaf parties: each receives an
input $x_{2,t}\in[5]$ and measures only the system received from
$S_{1,t}$, while the root Alice$_{1,1}$ receives an input
$x_{1,1}\in[10]$. Since \eqlink{eq:nm_condition} also holds for $K=2$ and
$m=5$, the same procedure applies, and the corresponding inequality is
given by

\begingroup\medmuskip=2mu\eqtop{inq2,5}
\begin{alignat}{6}
(\mathcal{I}^{2,5})_{n\text{-}l}&={}&&\langle A^{1,1}_{1}(A^{2,1}_{1}+A^{2,1}_{2})A^{2,2}_{1}&&{}+A^{1,1}_{2}(A^{2,1}_{2}+A^{2,1}_{3})A^{2,2}_{2}&&{}+A^{1,1}_{3}(A^{2,1}_{3}+A^{2,1}_{4})A^{2,2}_{3}&&{}+A^{1,1}_{4}(A^{2,1}_{4}+A^{2,1}_{5})A^{2,2}_{4}&&{}+A^{1,1}_{5}(A^{2,1}_{5}-A^{2,1}_{1})A^{2,2}_{5}\label{inq2,5}\\
&{}+{}&&A^{1,1}_{6}A^{2,1}_{1}(A^{2,2}_{1}+A^{2,2}_{2})&&{}+A^{1,1}_{7}A^{2,1}_{2}(A^{2,2}_{2}+A^{2,2}_{3})&&{}+A^{1,1}_{8}A^{2,1}_{3}(A^{2,2}_{3}+A^{2,2}_{4})&&{}+A^{1,1}_{9}A^{2,1}_{4}(A^{2,2}_{4}+A^{2,2}_{5})&&{}+A^{1,1}_{10}A^{2,1}_{5}(A^{2,2}_{5}-A^{2,2}_{1})\rangle \leq16\nonumber
\end{alignat}\endgroup
Following a similar SOS procedure to the one explained above, we get that $(\mathcal{I}^{2,5})^{\mathrm{opt}}_{Q}=20\cos\frac{\pi}{10}$. 

In case of the LNL model, without loss of generality, let us assume, $S_{1,1}$ is the local source and $S_{1,2}$ is the nonlocal no-signaling source that produces the correlations, satisfying the no-signaling conditions of \eqlink{eq:NScond}, given by
\begin{equation}
P_{\mathrm{NS}}(a^{2}_{1,1}, a_{2,2}|x_{1,1}, x_{2,2}) =
\begin{cases}
\frac{1}{2}, & \tilde{x}_{1,1} - x_{2,2} < 4,\; a^{2}_{1,1}\oplus a_{2,2} = 0\\
\frac{1}{2}, & \tilde{x}_{1,1} - x_{2,2} = 4,\; a^{2}_{1,1}\oplus a_{2,2} = 1\\
0, & \text{otherwise}
\end{cases}
\end{equation}

Together with the deterministic strategy $a_{2,1}=a^{1}_{1,1}=0$ for $S_{1,1}$, this provides $(\mathcal{I}^{2,5})^{\mathrm{max}}_{\mathrm{LNL}}=18<(\mathcal{I}^{2,5})^{\mathrm{opt}}_{Q}$. The two tests, \eqlink{inq3,5} and \eqlink{inq2,5}, are precisely those required by \thmlink{thm:FNN} for $n=3$ and $m=5$. Hence, if the observed statistics yield both $38<\mathcal{I}^{3,5}\leq40\cos\frac{\pi}{10}$ and $18<\mathcal{I}^{2,5}\leq20\cos\frac{\pi}{10}$, no source in $S_l$ or in $S_p$ can be local. Since any LNL model must contain a local source, FNN is certified across the network. We emphasize that different sets of measurement settings are considered for $\mathcal{I}^{3,5}$ and $\mathcal{I}^{2,5}$.
\end{widetext}

\end{document}